\documentclass[12pt]{article}
\usepackage{amsmath,amssymb,amsthm,mathrsfs}
\usepackage[margin=1.1in]{geometry}
\usepackage{graphicx}
\usepackage{hyperref}
\usepackage{bm}

\newtheorem{theorem}{Theorem}[section]
\newtheorem{proposition}[theorem]{Proposition}
\newtheorem{lemma}[theorem]{Lemma}

\newtheorem{definition}[theorem]{Definition}
\newtheorem{remark}[theorem]{Remark}

\newcommand{\B}{\mathcal{B}}
\newcommand{\R}{\mathbb{R}}
\newcommand{\dB}{d_{\mathrm{B}}}
\newcommand{\lmax}{\ell_{\max}}
\newcommand{\ess}{\mathrm{ess}}

\title{Renormalization Group Flow in Persistent Homology}
\author{Jeff Murugan$^{1,2}$\thanks{E-mail address: jeff.murugan@uct.ac.za}\\[4pt]
\normalsize\itshape $^{1}$The Laboratory for Quantum Gravity and Strings,\\
\normalsize\itshape Department of Mathematics and Applied Mathematics,\\
\normalsize\itshape University of Cape Town, Cape Town, South Africa, and\\
\normalsize\itshape $^{2}$National Institute for Theoretical and Computational Sciences (NITheCS),\\ \normalsize\itshape Stellenbosch, 7604, South Africa}
\date{}

\begin{document}
\maketitle

\begin{abstract}
\noindent
In topological data analysis, a feature is considered meaningful if it persists across scales. In physics, this same criterion is encoded in the renormalisation group (RG). In this article, we make this correspondence precise by constructing an RG flow on the space of persistence diagrams, under which filtration scales contract and short-lived
features are decimated. Persistence thereby acquires a dynamical meaning in that long-lived features are exactly those that survive
coarse-graining, and the full RG apparatus follows quite naturally. We also define a persistent
entropy and identify it as a genuine $c$-function. It is monotonic along the flow and
stationary precisely at fixed points. The nontrivial fixed points are power-law persistence measures whose exponent is the
persistent-homology fractal dimension, here recast as a critical exponent, with anomalous decay of total persistence as a computable signature. Datasets thus organise into universality classes according to the topology that coarse-graining cannot destroy.
\end{abstract}

\tableofcontents

\section{Introduction}

A recurring problem in data analysis is the extraction of robust
large-scale structure from finite or noisy datasets. In many
situations, the data are naturally represented as a finite collection
of points equipped with a metric or similarity measure, but the
underlying geometric or topological organisation of these points is
not immediately apparent. Topological data analysis (TDA) approaches
this problem by associating to the data a family of simplicial
complexes constructed at different spatial resolutions
\cite{Carlsson2009,EdelsbrunnerHarer}. As the resolution parameter
changes, new topological features may appear, merge, or disappear.
Persistent homology provides a systematic way of tracking this
evolution across scales \cite{ELZ2002,ZC2005}. To illustrate the basic idea, consider a finite point cloud sampled
from a circle. At very small scales, the points appear disconnected.
As the scale increases, nearby points become connected and eventually
form a loop. At still larger scales, the interior of the loop fills in
and the topology becomes contractible. Persistent homology records the range of scales over which each of these topological features persist and has emerged as a central tool in TDA. In this sense, it provides a robust and
stable summary of multiscale topological structure in data.\\

\noindent
Given a filtered simplicial complex
\begin{equation}
K_\bullet = \{K_\epsilon\}_{\epsilon\geq 0}, \qquad
K_\epsilon \subseteq K_{\epsilon'} \ \text{ for } \epsilon \leq \epsilon',
\label{eq:filtration}
\end{equation}
persistent homology assigns to each homological degree $k$ a
persistence module $H_k(K_\bullet): \epsilon \mapsto H_k(K_\epsilon)$,
whose structure is concisely encoded by a persistence diagram (or
barcode). Each interval $[b,d)$ in the diagram records the birth and
death of a homological feature across the filtration, thereby
capturing how topological structure emerges and disappears as the
observation scale $\epsilon$ varies. A central strength of persistent homology is its stability (see, for example, \cite{Murugan:2019alb} for a pedagogical introduction to TDA and its robustness); small
perturbations of the input data lead to controlled changes in the
persistence diagram, as measured for instance by the bottleneck or
interleaving distances \cite{CEH2007,CdSGO}. This robustness has
underpinned a wide range of applications, from shape analysis and
signal processing to dynamical systems and machine learning.
Conceptually, persistent homology provides a means of separating
``signal'' from ``noise,'' with long-lived intervals interpreted as
meaningful topological features and short-lived intervals as artefacts
of sampling or metric fluctuations. Despite its intrinsically
multiscale nature, however, persistent homology is fundamentally
kinematic. The filtration parameter $\epsilon$ indexes a family of
nested spaces, but does not correspond to any dynamical evolution. It
simply organises information across scales without specifying how
structure transforms under the elimination of fine-scale degrees of freedom.\\

\noindent
In contrast, the renormalisation group (RG), originating in
statistical physics and quantum field theory, provides a framework for understanding how systems change under coarse-graining. Mathematically speaking, an RG \textit{flow} is typically formulated as a semigroup acting on a space of models or configurations, integrating out short-scale structure while rescaling the remaining degrees of freedom. This perspective yields some powerful physical consequences, including the emergence of universal
behaviour at large scales, the classification of fixed points, and monotonicity principles governing the flow of effective degrees of freedom, of which Zamolodchikov's $c$-theorem in two-dimensional conformal field theories is perhaps the most celebrated example \cite{Zam1986}. The
conceptual similarity between persistent homology and RG is
immediate; both concern the behaviour of structure across scales. However, the roles played by scale are quite different. In TDA, the filtration parameter $\epsilon$ probes structure at different resolutions, while in RG, the flow parameter encodes an active
coarse-graining process. This distinction suggests the possibility of enriching TDA with an additional layer of structure, namely a dynamical flow
acting on topological summaries themselves, rather than merely
indexing them.\\

\noindent
In this paper, we develop just such a framework by introducing
coarse-graining flows \emph{on the space of persistence diagrams}.
Concretely, let $\mathscr D$ denote the space of persistence diagrams,
regarded as locally finite multisets or, more generally, locally
finite measures (such as probability measures) \cite{MileykoMukherjeeHarer,DivolLacombe}, on the (real)
open half-plane $\{(b,d): d > b\}$, equipped with the bottleneck or
Wasserstein metrics. We then define a one-parameter semigroup of transformations
\begin{equation}
R_t : \mathscr D \longrightarrow \mathscr D, \qquad t \geq 0,
\end{equation}
combining a uniform rescaling of filtration scales with the decimation
of intervals of small lifetime. This promotes barcodes from static
summaries to dynamical objects, $\B_k(0) \mapsto \B_k(t)$, evolving
under coarse-graining. We emphasise at the outset that the flow is
defined intrinsically on diagrams; the question of whether and when it
lifts to an operation on filtered complexes themselves is an
interesting one, which we discuss in Section~\ref{sec:discussion}, but
nothing in the present framework depends on such a lift. This perspective leads naturally to several questions. 
\begin{itemize}
    \item First, in what
precise sense is the combined rescaling-and-decimation a semigroup,
and what is its infinitesimal generator?
\item Second, do there exist scalar
functionals of persistence diagrams that behave monotonically along
the flow, providing analogues of $c$-theorems?
\item Third, what are the
fixed points and asymptotic behaviours of these flows, and to what
extent do they exhibit universality across different classes of data?
\end{itemize}
\noindent
We answer these questions as follows. In Section~\ref{sec:flow} we
show that the flow admits an exact reformulation as a \emph{running
cutoff} acting on the initial diagram, from which the semigroup
property is immediate, and we derive the associated transport equation
on barcode densities. In Section~\ref{sec:monotonicity} we prove two
monotonicity results of different strengths. The first is that the \textit{total persistence}
decreases monotonically along the flow. This is an elementary
statement in the spirit of Boltzmann's $H$-theorem, but it fails to be
a $c$-theorem in the strict sense because total persistence is
stationary only when it vanishes. The \emph{persistent entropy} of the diagram \cite{AtienzaGDRucco}, on the other hand, is exactly invariant under the rescaling component of the flow and strictly decreases at every decimation event. It is stationary precisely at fixed points and takes distinct constant values on distinct fixed points. It is therefore a genuine $c$-function for the flow, and Theorem~\ref{thm:entropy} is
the central result of this paper. Section~\ref{sec:square}
illustrates the flow in a completely solvable example. In
Section~\ref{sec:fixedpoints} we classify fixed points. Exact fixed
points on finite diagrams are trivial, indeed, every finite diagram reaches the trivial fixed point in \emph{finite} RG time, but scale-covariant eigen-diagrams exist as measure-valued diagrams with power-law lifetime densities $\rho(\ell) \propto \ell^{-(1+\alpha)}$.
The exponent $\alpha$ coincides with the persistent-homology fractal
dimension of Adams et al.\ \cite{AdamsFractal} and Schweinhart
\cite{Schweinhart2020,Schweinhart2021}. Our contribution is to exhibit
the dynamical flow for which these scaling measures are the fixed
points, together with a $c$-function that is stationary exactly on
them. Fractal data realise such fixed points in an intermediate
scaling window, with a characteristic anomalous decay
$C^{(p)}(t)\sim e^{-\gamma(p)t}$, $\gamma(p)=\min(p,\alpha)$, of total
persistence, and log-periodic modulation reflecting \emph{discrete} scale
invariance \cite{Sornette1998}. Section~\ref{sec:discussion} situates
the construction within the TDA literature, states its limitations, and outlines future research directions.\\

\noindent
More broadly, our construction provides a bridge between TDA and ideas from statistical physics, introducing a dynamical viewpoint on topological summaries of data. By endowing persistence diagrams with an RG flow, we open the possibility of studying scale evolution, fixed points, and universality within a unified topological framework.

\section{Persistent homology and persistence diagrams}
\label{sec:PH}

Persistent homology provides a multiscale description of topological structure in filtered spaces. In this section, we briefly review the basic constructions and establish notation used throughout the paper. Our stating point will be the filtered simplicial complex \eqref{eq:filtration}, examples of which include Vietoris--Rips and \v{C}ech filtrations
constructed from finite metric spaces or point clouds. For each
homological degree $k$, the inclusion maps $K_\epsilon
\hookrightarrow K_{\epsilon'}$ induce linear maps $H_k(K_\epsilon)
\to H_k(K_{\epsilon'})$. The collection of vector spaces
$\{H_k(K_\epsilon)\}_{\epsilon\geq0}$, together with these induced
maps, defines a persistence module $P_k(K_\bullet)$
\cite{ZC2005,CdSGO}. Intuitively, persistent homology tracks the
appearance and disappearance of $k$-dimensional topological features
as the filtration parameter varies. The interpretation of
low-dimensional homology groups is standard:
\begin{equation}
\begin{array}{c|l}
k & \text{Topological feature}\\
\hline
0 & \text{connected components}\\
1 & \text{loops or cycles}\\
2 & \text{voids or cavities}
\end{array}
\end{equation}
\noindent
Under suitable finiteness conditions, persistence modules admit interval decompositions. As such, we can represent the
persistence module by a multiset of intervals $I_a = [b_a, d_a)$,
where $b_a$ and $d_a$ denote the birth and death parameters of a
particular topological feature. The collection of such intervals is
called the \textbf{persistence diagram} (or barcode) in degree $k$,
and denoted
\begin{equation}
\mathscr B_k = \{I_a = [b_a, d_a)\}_a\,.
\end{equation}
Equivalently, we may regard the persistence diagram as a multiset of
points $(b_a,d_a)$ in the half-plane $\{(b,d)\in\R^2: d\geq b\}$. The
quantity $\ell_a = d_a - b_a$ is called the \textbf{lifetime} or
persistence of the feature. Features with large lifetime are generally
interpreted as robust large-scale topological structures, while
short-lived features are often regarded as arising from noise or
fine-scale fluctuations.\\

\noindent
Persistence diagrams enjoy several important stability properties. In
particular, small perturbations of the underlying filtered complex
lead to controlled changes in the persistence diagram under metrics
such as the bottleneck distance
\begin{equation}
\dB(\mathscr B,\mathscr B') = \inf_{\eta}\,\sup_{x}\,\|x - \eta(x)\|_\infty\,,
\end{equation}
where the infimum runs over partial matchings $\eta$ between the two
diagrams in which unmatched points are paired with the diagonal
$\{d=b\}$ \cite{CEH2007}. We will also make use of the viewpoint of
\cite{MileykoMukherjeeHarer,DivolLacombe}, in which persistence
diagrams are regarded as locally finite measures on the open
half-plane $\Omega = \{(b,d): d>b\}$. A finite diagram corresponds to
a finite sum of Dirac point masses, but the measure-theoretic setting admits
more general objects, and we will see in Section~\ref{sec:fixedpoints} that the natural fixed points of our flow live precisely in this larger space. In what follows, we will denote by $\mathscr D$ the space of such generalised diagrams. In the present work, persistence diagrams play a dual role. First,
they provide the standard summary of topological structure across
filtration scales. Second, and more importantly for our purposes, they
will be treated as dynamical objects evolving under coarse-graining
transformations. The central goal of this paper is to introduce and
study such flows systematically.

\section{A minimal formulation of RG flows}
\label{sec:minimal}

The idea of a renormalisation group (RG) flow originates in the study
of multiscale structure in statistical physics and quantum field
theory. In its most abstract form, an RG flow describes how a system
transforms under repeated coarse-graining, with an associated
rescaling of parameters. While the classical formulation is
model-dependent, the essential structure can be captured in a general,
model-independent way. To that end, we will adopt the following minimal definition. Let $\mathscr{X}$ be a space of objects (for example, functions,
measures, or combinatorial structures). A \textbf{renormalisation
group flow} on $\mathscr{X}$ is a family of maps \cite{Bauerschmidt2019},
\begin{equation}
R_t : \mathscr{X} \to \mathscr{X},
\end{equation}
with $t\geq0$, satisfying:
\begin{enumerate}
\item a semigroup property, $R_0 = \mathrm{id}$ and
$R_t \circ R_s = R_{t+s}$;
\item continuity (when applicable), in the sense that the map
$t \mapsto R_t(x)$ is continuous for each $x\in\mathscr{X}$ away from
a discrete set of transition times.
\end{enumerate}
The parameter $t$ represents the degree of coarse-graining. Increasing
$t$ corresponds to progressively removing fine-scale structure. In
many settings, an RG transformation consists of two components: a
coarse-graining step, which reduces the complexity of the object by
eliminating small-scale structure, and a rescaling step, which restores the system to a comparable reference scale. Formally, we may write
\begin{equation}
R_t = S_t \circ C_t,
\label{eq:SC}
\end{equation}
where $C_t$ denotes coarse-graining and $S_t$ denotes rescaling. While
this decomposition is not unique, it provides a useful conceptual
guide. An object $x\in\mathscr{X}$ is called a \textbf{fixed point} of
the RG flow if $R_t(x)=x$ for all $t\geq0$. More generally, we will be
interested in the asymptotic behaviour of trajectories
$x(t) := R_t(x)$ as $t\to\infty$. In many contexts, distinct initial
objects may converge (in an appropriate sense) to the same fixed
point, leading to notions of universality. A central 
feature of many RG flows is the existence of scalar functionals
$C:\mathscr{X}\to\R$ that are monotone along the flow in the sense
that
\begin{equation}
C(R_t(x)) \leq C(x), \qquad t\geq0\,.
\end{equation}
Such functionals quantify the effective ``complexity'' of the system
and provide a means of organising RG trajectories. In physical
contexts these are often referred to as $c$-functions
\cite{Zam1986}; a genuine $c$-function is, in addition, stationary
precisely at fixed points of the flow, so that its constant values
label and distinguish fixed points. We will be careful to maintain
this distinction, between mere monotone functionals and genuine
$c$-functions, in what follows.\\

\noindent
The purpose of this paper is to instantiate this abstract framework in
the setting where $\mathscr{X} = \mathscr D$, the space of persistence diagrams of
Section~\ref{sec:PH}. In this context, coarse-graining corresponds to
the removal of short-lived topological features, while rescaling
corresponds to a uniform contraction of filtration scales. RG
trajectories are then curves $\mathscr B(t) = R_t\mathscr B(0)$ in diagram space, and
monotone functionals arise from scalar quantities derived from the
diagram. In the following sections, we will make these constructions precise and
study their consequences.

\section{The flow on diagrams}
\label{sec:flow}

We now define the flow precisely and establish its basic 
properties. Throughout, $\mathscr B$ denotes a persistence diagram in a fixed
homological degree $k$ (we will suppress the subscript where no confusion
arises), with intervals $I_a = [b_a,d_a)$ and lifetimes
$\ell_a = d_a - b_a$. Essential intervals (those with
$d_a = \infty$) are carried along unchanged by all operations below;
statements about lifetimes will refer to the finite intervals.

\subsection{Definition of the flow}

The guiding principle is that coarse-graining should progressively
suppress features supported only at small scales, while retaining
structures that remain stable over a broad range of scales. Fix once
and for all a decimation scale $\Lambda>0$. The RG transformation has
two components:
\begin{enumerate}
\item \textbf{Rescaling.} For $t\geq0$, define
$S_t: [b,d) \mapsto [e^{-t}b,\, e^{-t}d)$, so that
\begin{equation}
b_a(t) = e^{-t}b_a(0), \qquad d_a(t) = e^{-t}d_a(0),
\qquad \ell_a(t) = e^{-t}\ell_a(0)\,.
\label{eq:rescaling}
\end{equation}
\item \textbf{Decimation.} An interval is deleted at the first time
its lifetime falls below the decimation scale:
\begin{equation}
I_a \ \text{deleted at time } t \quad \text{whenever} \quad
\ell_a(t) < \Lambda\,.
\label{eq:decimation}
\end{equation}
\end{enumerate}
The composite $R_t$ applies both operations continuously in $t$. The
rescaling alone is manifestly a semigroup. The combined operation
requires more care, since decimation is a projection rather than a
one-parameter family. The following reformulation resolves the issue
completely.

\subsection{The running-cutoff reformulation}

\begin{lemma}[Running cutoff]
\label{lem:runningcutoff}
Let $\mathscr B$ be a persistence diagram and 
$\mathscr B|_{\{\ell\geq\lambda\}}$ its restriction to
intervals of lifetime at least $\lambda$ (essential intervals
included). Then, for all $t\geq0$,
\begin{equation}
R_t\mathscr B \;=\; e^{-t}\cdot\Big(\mathscr B|_{\{\ell\,\geq\,\Lambda e^{t}\}}\Big)\,,
\label{eq:runningcutoff}
\end{equation}
where $e^{-t}\cdot(\,\cdot\,)$ denotes the uniform rescaling
\eqref{eq:rescaling}.
\end{lemma}

\begin{proof}
Under the flow, the lifetime of interval $I_a$ at time $s\leq t$ is
$e^{-s}\ell_a(0)$, which is strictly decreasing in $s$. Hence $I_a$
survives to time $t$ if and only if $e^{-t}\ell_a(0)\geq\Lambda$,
\textit{i.e.}\ if and only if $\ell_a(0)\geq\Lambda e^{t}$. The surviving
intervals carry their rescaled endpoints \eqref{eq:rescaling}.
\end{proof}

\noindent
In other words, the flow at time $t$ is exactly equivalent to
truncating the \emph{initial} diagram at the running cutoff
\begin{equation}
\Lambda(t) := \Lambda\, e^{t}
\end{equation}
and rescaling. In the original units, one integrates out all features below an exponentially growing scale. This is the precise sense in which the flow is Wilsonian \cite{Bauerschmidt2019}. The semigroup property is now also immediate.

\begin{proposition}[Semigroup property]
\label{prop:semigroup}
The maps $\{R_t\}_{t\geq0}$ of Lemma~\ref{lem:runningcutoff} satisfy
$R_0=\mathrm{id}$ and $R_t\circ R_s = R_{t+s}$ for all $s,t\geq0$.
\end{proposition}

\begin{proof}
$R_s\mathscr B$ consists of intervals with $\ell_a(0)\geq\Lambda e^{s}$,
rescaled to lifetimes $e^{-s}\ell_a(0)$. Applying $R_t$ retains those
with $e^{-s}\ell_a(0)\geq\Lambda e^{t}$, i.e.\
$\ell_a(0)\geq\Lambda e^{t+s}$, a condition that subsumes the first, and rescales by a further $e^{-t}$. The result is precisely
$R_{t+s}\mathscr B$.
\end{proof}

\begin{remark}[Scope of the semigroup property]
\label{rem:scope}
The proof uses two facts: the decimation criterion depends on the
lifetime alone, and lifetimes contract monotonically under the
rescaling. A more general decimation rule depending separately on
birth and death, for instance, a sink profile
$\Gamma_\Lambda(b,d)$ that is not a function of $d-b$ alone, does
\emph{not} in general define a semigroup, because a bar may exit and
re-enter the deletion region. The transport equation \eqref{eq:transport}
below therefore defines a broader class of flows than the semigroup
of Proposition~\ref{prop:semigroup}; when we speak of ``the RG flow''
without qualification, we will mean the lifetime-cutoff flow of
Lemma~\ref{lem:runningcutoff}.
\end{remark}

\subsection{Infinitesimal generator and transport equation}

To describe the dynamics continuously, it is convenient to introduce
the barcode density
\begin{equation}
\rho_k(b,d;t) = \sum_a \delta\big(b - b_a(t)\big)\,
\delta\big(d - d_a(t)\big)\,,
\label{eq:density}
\end{equation}
a measure-valued representation of the diagram evolving under RG time
$t$. In the generalised setting of Section~\ref{sec:PH}, $\rho_k$ may
be any locally finite measure on $\Omega$. The infinitesimal generator
of the flow is\footnote{See, for example, \cite{DePhilippisFigalli2014} for some recent developments.}
\begin{equation}
\partial_t\rho_k = \partial_b(b\,\rho_k) + \partial_d(d\,\rho_k)
- \Gamma_\Lambda\,\rho_k\,.
\label{eq:transport}
\end{equation}
The first two terms are the continuity-equation form of the uniform
contraction $\dot b = -b$, $\dot d = -d$, generating the flow toward the origin in the $(b,d)$-plane; the final term implements decimation. For the hard lifetime cutoff, decimation is most cleanly expressed not through a singular sink profile but directly as the restriction in
Lemma~\ref{lem:runningcutoff}; smooth decimation profiles
$\Gamma_\Lambda(b,d)\geq0$ supported near $d-b\lesssim\Lambda$
interpolate toward it and may be better adapted to particular
applications, subject to the caveat of Remark~\ref{rem:scope}.\\

\noindent
Equation~\eqref{eq:transport} may be interpreted as a transport
equation on persistence diagrams. The rescaling terms induce a flow
toward the origin, while the sink term progressively removes intervals
approaching the diagonal, which therefore plays the role of an
absorbing boundary corresponding to vanishing persistence. Written in
terms of the lifetime variable alone, the lifetime density
$n(\ell;t) = \int db\, \rho_k(b, b+\ell; t)$ satisfies
\begin{equation}
\partial_t n = \partial_\ell(\ell\, n) \qquad (\ell > \Lambda)\,,
\label{eq:lifetimetransport}
\end{equation}
with the absorbing condition at $\ell=\Lambda$. This one-dimensional
form will be the workhorse of Section~\ref{sec:fixedpoints}.

\noindent
This formulation parallels the structure of Wilsonian
renormalisation, in which short-distance degrees of freedom are
progressively integrated out while large-scale observables remain
stable. In the present setting, persistence diagrams encode the
response of topological features to repeated coarse-graining, with
interval lifetime playing the role of a scale-dependent stability
measure.

\subsection{Metric properties of the flow}

Since diagram space carries the bottleneck metric, it is natural to ask how the flow interacts with it.

\begin{proposition}[Stability of trajectories up to the cutoff scale]
\label{prop:stability}
For any two diagrams $\mathscr B,\mathscr B'$ and any $t\geq0$,
\begin{equation}
\dB\big(R_t\mathscr B,\, R_t\mathscr B'\big) \;\leq\; e^{-t}\,\dB(\mathscr B,\mathscr B') \;+\; \Lambda\,.
\end{equation}
\end{proposition}

\begin{proof}
Write $R_t = e^{-t}\cdot T_{\Lambda e^t}$ with
$T_\lambda$ the truncation at lifetime $\lambda$, by
Lemma~\ref{lem:runningcutoff}. Truncation moves a diagram by at most
half the largest deleted lifetime in bottleneck distance (deleted
points are matched to the diagonal), so
$\dB(T_\lambda\mathscr B, \mathscr B)\leq\lambda/2$. The uniform rescaling by $e^{-t}$
scales $\dB$ by exactly $e^{-t}$. The triangle inequality then gives
$\dB(R_t\mathscr B, R_t\mathscr B') \leq e^{-t}\big(\tfrac{\Lambda e^t}{2} +
\dB(\mathscr B,\mathscr B') + \tfrac{\Lambda e^t}{2}\big)$.
\end{proof}

\noindent
It is worth remarking that the additive constant $\Lambda$ cannot be removed. This is because truncation is not
Lipschitz, since two diagrams containing bars on opposite sides of the cutoff separate under it. This is in fact the correct statement of universality in the present setting; RG trajectories of
nearby diagrams track each other \emph{up to cutoff-scale effects},
exactly as effective descriptions in physics agree up to
scheme-dependent contributions at the cutoff.

\section{Monotonicity, an $H$-theorem, and a $c$-function}
\label{sec:monotonicity}

One key feature of renormalisation group flows is
the existence of scalar quantities that decrease monotonically under
coarse-graining. In statistical physics or quantum field theory, for example, such
monotonic quantities are often interpreted as a measure of the effective number of degrees of freedom remaining at a given scale. The canonical
example of such a quantity is Zamolodchikov's $c$-function in two-dimensional quantum
field theory \cite{Zam1986}. In the current context, persistence
diagrams also admit natural scalar measures of topological complexity. We will 
focus on two. The first of these, \textit{total persistence}, yields an elementary monotonicity
statement in the spirit of Boltzmann's $H$-theorem. For the second we turn to \textit{persistent
entropy}, which we show is a genuine $c$-function in the sense that it is monotonic,
stationary precisely at fixed points, and taking distinct constant values on distinct fixed points.

\subsection{Total persistence: an $H$-theorem}
\label{sec:totalpersistence}

Let $\mathscr B_k = \{I_a=[b_a,d_a)\}_a$ be the persistence diagram in degree
$k$. For $p>0$, define the \textbf{$p$-total persistence}
\begin{equation}
C^{(p)}_k(\mathscr B_k) := \sum_a (d_a-b_a)^p = \sum_a \ell_a^{\,p}\,,
\label{eq:totalpersistence}
\end{equation}
where the sum runs over finite intervals. Two regularisation remarks are in order, both of which will matter later. First, $C^{(p)}_k$
ignores essential (infinite) bars by definition; an $H_0$ essential
class $[0,\infty)$, or the essential homology of a sampled manifold,
persists along the entire flow without contributing to
$C^{(p)}_k$. Second, $C^{(p)}_k$ does not characterise the diagram. Indeed, distinct diagrams can share all their total persistences at a given
$p$, for example $\mathscr B=\{[0,2)\}$ and $\mathscr B'=\{[0,1),[0,1)\}$ have
$C^{(1)}(\mathscr B)=C^{(1)}(\mathscr B')=2$. Total persistence and related
quantities have been studied extensively in TDA, particularly in
connection with stability, convergence, and statistical properties of
persistence diagrams \cite{CEH2007,MileykoMukherjeeHarer}; the sums
\eqref{eq:totalpersistence} also underlie the persistent-homology
fractal dimensions of \cite{AdamsFractal,Schweinhart2020}, a
connection we return to in Section~\ref{sec:fixedpoints}.\\

\noindent
Within the RG framework, total persistence acquires a dynamical
interpretation. By Lemma~\ref{lem:runningcutoff},
\begin{equation}
C^{(p)}_k(t) = e^{-pt}\!\!\sum_{a\,:\,\ell_a(0)\geq\Lambda e^t}\!\!
\ell_a(0)^p\,.
\label{eq:Cpt}
\end{equation}
Between deletion events the surviving set is constant and
\begin{equation}
\frac{d}{dt}C^{(p)}_k(t) = -p\, C^{(p)}_k(t)\,,
\label{eq:Cpdecay}
\end{equation}
while at each deletion event a strictly positive term is removed from
the sum. We record the immediate consequence.

\begin{proposition}[Monotonicity of total persistence]
\label{prop:Hthm}
Along the RG flow, $C^{(p)}_k(t)$ is monotonically nonincreasing for
every $p>0$. It decays exponentially at rate $p$ between deletion
events and jumps downward at each deletion. Moreover, $C^{(p)}_k$ is
strictly decreasing whenever at least one finite interval survives,
and vanishes identically once all finite intervals have been removed.
\end{proposition}

\begin{proof}
Immediate from \eqref{eq:Cpt} and \eqref{eq:Cpdecay}; a constant
solution of \eqref{eq:Cpdecay} vanishes, and each finite bar
contributes a strictly positive term.
\end{proof}

\noindent
We stress what Proposition~\ref{prop:Hthm} is and is not. It is a
monotonicity statement of $H$-theorem type; a Lyapunov functional
decreasing toward an absorbing state. It is \emph{not} a $c$-theorem
in the strict Zamolodchikov sense, for the reason that
$C^{(p)}_k$ is stationary only when it vanishes. It decays even
along stretches of the flow on which nothing topological happens,
because the rescaling alone drives it. A genuine $c$-function should
be blind to the inert rescaling and respond only to the
coarse-graining, so that its stationarity detects fixed points. We construct exactly such a quantity next.

\subsection{Persistent entropy is a $c$-function}
\label{sec:entropy}

Given a diagram with finite intervals of lifetimes
$\{\ell_a\}_{a=1}^N$ ($N\geq1$) and total persistence
$L=\sum_a\ell_a$, define the normalised weights and the
\textbf{persistent entropy} \cite{AtienzaGDRucco}
\begin{equation}
p_a := \frac{\ell_a}{L}\,, \qquad
E(\mathscr B) := -\sum_{a=1}^N p_a \log p_a \,,
\label{eq:persistententropy}
\end{equation}
with the convention $E(\mathscr B):=0$ for diagrams with at most one finite
interval. Note that $E$ is dimensionless in that it depends only on the \emph{relative} distribution of lifetimes. Its interpretation as a
count of effective topological degrees of freedom is also clear. For $N$ bars of equal lifetime, $E=\log N$, and in general $e^{E}\leq N$
measures the effective number of comparably persistent features.
We now make two elementary, but key, observations.

\begin{lemma}[Rescaling invariance]
\label{lem:Einvariance}
$E$ is invariant under the rescaling component $S_t$ of the flow in the sense that the weights $p_a=\ell_a/L$ are unchanged by
$\ell_a\mapsto e^{-t}\ell_a$.
\end{lemma}

\begin{lemma}[Strict decrease under decimation]
\label{lem:Emajorization}
Let $\mathscr B$ have $N\geq2$ finite intervals with weights
$p_1\geq p_2\geq\cdots\geq p_N>0$, and let $\mathscr B'$ be the diagram
obtained by deleting the interval of smallest lifetime. Then
$E(\mathscr B') < E(\mathscr B)$.
\end{lemma}

\begin{proof}
Write $q:=p_N\in(0,1)$ for the deleted weight. The renormalised
weights of $\mathscr B'$ are $p'_a = p_a/(1-q)$ for $a=1,\dots,N-1$. Pad $p'$
with a final zero so that both weight vectors have length $N$, and
compare partial sums in decreasing order. Then, for $1\leq k\leq N-1$,
\begin{equation}
\sum_{a=1}^k p'_a \;=\; \frac{1}{1-q}\sum_{a=1}^k p_a
\;\geq\; \sum_{a=1}^k p_a\,,
\end{equation}
with equality of the full sums, $\sum_a p'_a = \sum_a p_a = 1$. Hence
$p'$ majorises $p$, written $p \prec p'$. Shannon entropy is strictly
Schur-concave, so $E(p')\leq E(p)$ with equality only if $p'$ is a
permutation of $p$, which is impossible for $q>0$. Deletion events
removing several intervals at once can be handled by iterating the
argument.
\end{proof}

\begin{theorem}[Persistent entropy is a $c$-function for the RG flow]
\label{thm:entropy}
Along the RG flow on finite diagrams:
\begin{enumerate}
\item $E(t):=E(\mathscr B(t))$ is monotonically nonincreasing;
\item $E$ is constant on an interval $[t_1,t_2]$ of RG time if and only if no intervals are deleted during $[t_1,t_2]$;
\item $E$ decreases strictly at every deletion event (while at least
two finite intervals remain);
\item at the trivial infrared fixed point, $E=0$.
\end{enumerate}
\end{theorem}

\begin{proof}
Between deletion events the flow acts by pure rescaling, under which
$E$ is constant by Lemma~\ref{lem:Einvariance}. At deletion events $E$
strictly decreases by Lemma~\ref{lem:Emajorization}. Statements
(1)--(3) then follow, while (4) is simply the convention in
\eqref{eq:persistententropy} applied to a diagram with no finite
intervals.
\end{proof}

\noindent
Theorem~\ref{thm:entropy} supplies precisely the structure that
Proposition~\ref{prop:Hthm} lacks. The entropy is inert under the
trivial part of the flow and responds only to the genuine
coarse-graining in that its stationarity \emph{detects} fixed points. In
Section~\ref{sec:fixedpoints} we will see that scale-invariant fixed
points carry a constant entropy $E_*>0$ determined by their scaling
exponent, so that, as in the case of central charge in two dimensions,
the values of $E$ label fixed points and the flow connects them
monotonically, with $E_{\mathrm{UV}} \geq E_{\mathrm{IR}}$. We regard
$E$ as the correct topological $c$-function, and $C^{(p)}_k$ as the
accompanying (weaker, but computationally convenient) monotone
functional.\\

\noindent
It is worth noting here that, persistent entropy itself is a standard quantity in TDA, introduced in \cite{AtienzaGDRucco} and studied further in connection with stability and feature/noise separation. What is new here is not the functional
but the theorem that $E$ is a Lyapunov function for a dynamical system on diagram space, stationary exactly at its fixed points. To our
knowledge no flow with this property has previously been exhibited.

\section{An explicit example: a square point cloud}
\label{sec:square}

We will now illustrate the RG flow explicitly in a simple example for
which the persistence diagrams and their evolution can be computed
analytically.

\begin{figure}[t]
\centering
\includegraphics[width=0.85\textwidth]{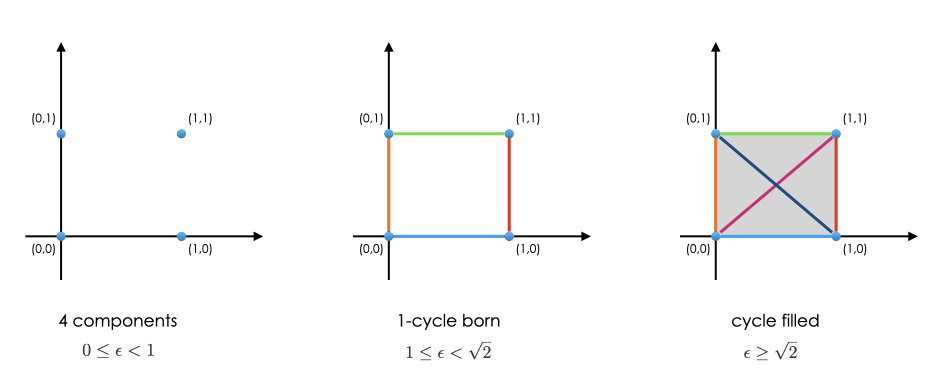}
\caption{Vietoris--Rips filtration of four points on a unit square.}
\label{fig:square}
\end{figure}
\noindent
To that end, consider the finite metric space
$X=\{(0,0),(1,0),(1,1),(0,1)\}\subset\R^2$, consisting of the four
vertices of a unit square equipped with the Euclidean metric (see
Figure~\ref{fig:square}). We study the Vietoris--Rips filtration
$\mathrm{VR}_\epsilon(X)$, whose simplices are determined by subsets
of points of diameter at most $\epsilon$. The geometry of the square
immediately determines the critical filtration scales. Adjacent
vertices are separated by distance $1$, while diagonally opposite
vertices are separated by distance $\sqrt2$. As a result, the
Vietoris--Rips filtration undergoes two topological transitions:
\begin{enumerate}
\item at $\epsilon=1$, edges connecting adjacent vertices appear,
producing a one-dimensional cycle;
\item at $\epsilon=\sqrt2$, diagonal edges appear and, since the full
simplex on the four vertices then has diameter $\sqrt2$, all higher
simplices appear simultaneously, destroying the cycle.
\end{enumerate}
The filtration may therefore be described schematically as
\begin{equation}
\mathrm{VR}_\epsilon(X) =
\begin{cases}
\text{4 disconnected points}, & 0\leq\epsilon<1,\\
\text{a square cycle}, & 1\leq\epsilon<\sqrt2,\\
\text{a filled simplex}, & \epsilon\geq\sqrt2.
\end{cases}
\end{equation}
\noindent
At degree $k=0$, the filtration begins with four connected components,
which merge into one at $\epsilon=1$. The $H_0$ persistence diagram
contains one essential interval and three finite intervals:
$\mathscr B_0=\{[0,\infty),[0,1),[0,1),[0,1)\}$. At degree $k=1$, a single
loop appears at $\epsilon=1$ and disappears at $\epsilon=\sqrt2$:
$\mathscr B_1=\{[1,\sqrt2)\}$, with lifetime $\ell_{H_1}=\sqrt2-1$. In this
example the loop is therefore \emph{less} persistent than the,
admittedly less topologically interesting, finite $H_0$ features.\\

\noindent
Applying the flow, the finite $H_0$ intervals evolve as
$[0,1)\mapsto[0,e^{-t})$ and the $H_1$ interval as
$[1,\sqrt2)\mapsto[e^{-t},\sqrt2\,e^{-t})$ so that
\begin{align}
\mathscr B_0(t) &= \{[0,\infty),\,[0,e^{-t}),\,[0,e^{-t}),\,[0,e^{-t})\},\\
\mathscr B_1(t) &= \{[e^{-t},\,\sqrt2\,e^{-t})\}\,.
\end{align}
By Lemma~\ref{lem:runningcutoff}, the $H_1$ bar survives while
$\sqrt2-1\geq\Lambda e^t$ and each finite $H_0$ bar while
$1\geq\Lambda e^t$, so the deletion times are
\begin{equation}
t_{H_1} = \log\frac{\sqrt2-1}{\Lambda}\,, \qquad
t_{H_0} = \log\frac{1}{\Lambda}\,,
\end{equation}
and since $\sqrt2-1<1$ we have $t_{H_1}<t_{H_0}$ and the cycle is
eliminated before the connected-component bars. For
$t\geq t_{H_0}$ the diagram is exactly $\mathscr B_{\mathrm{IR}}=\{[0,\infty)\}$. Note that the trivial fixed point is reached in \emph{finite} RG
time, a general phenomenon that we will return to in
Proposition~\ref{prop:finitetime}.\\

\begin{figure}[t]
\centering
\includegraphics[width=0.5\textwidth]{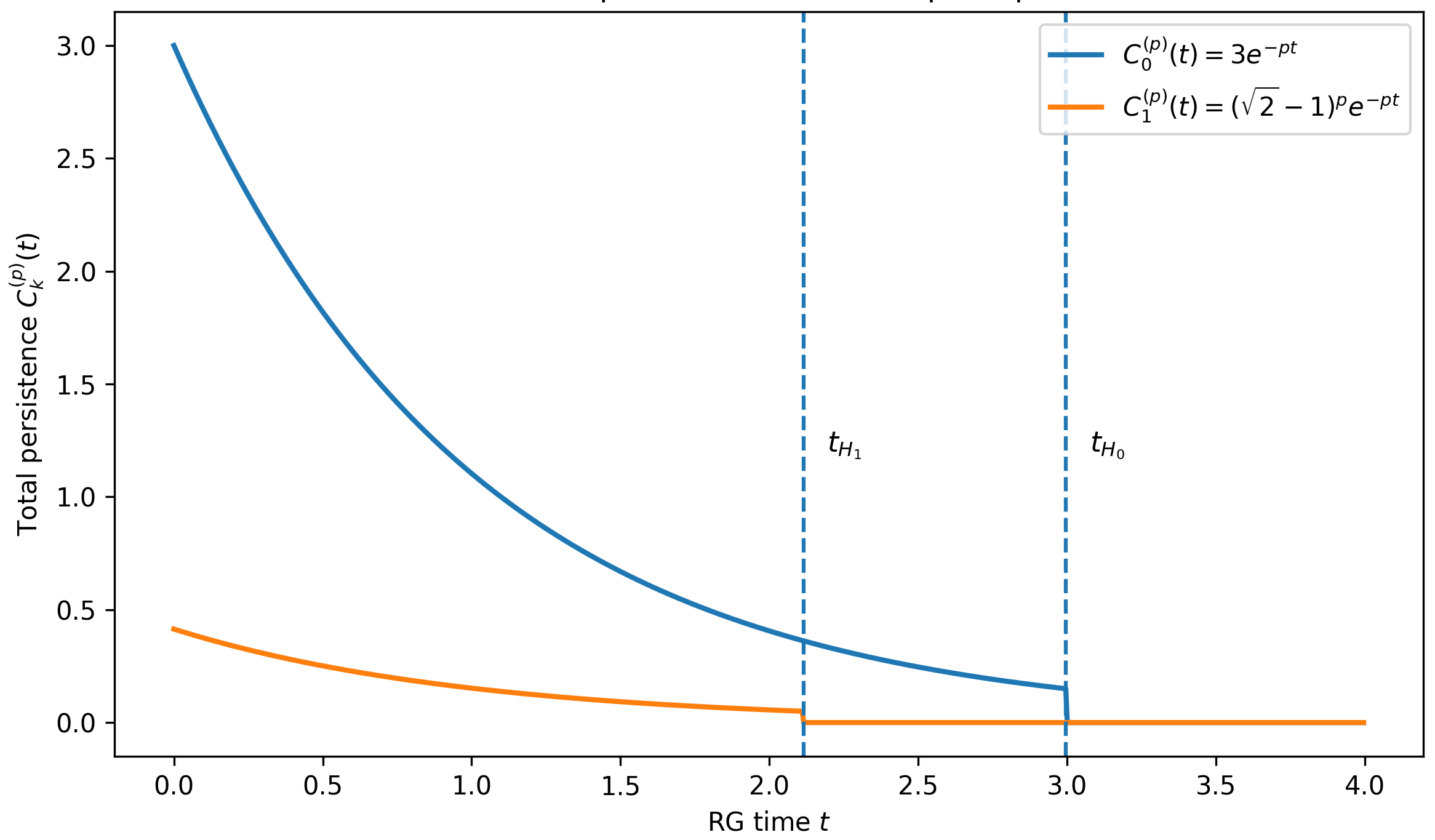}
\caption{RG flow of total persistence for the square point cloud.
Downward jumps occur at the deletion times $t_{H_1}$ and $t_{H_0}$.}
\label{fig:cflow}
\end{figure}

\noindent
The two monotone functionals of Section~\ref{sec:monotonicity} behave
quite differently along this trajectory, and the contrast is
instructive. Total persistence decays continuously and jumps,
\begin{equation}
C^{(p)}_0(t) = 3e^{-pt}\ \ (t<t_{H_0})\,,\qquad
C^{(p)}_1(t) = (\sqrt2-1)^p e^{-pt}\ \ (t<t_{H_1})\,,
\end{equation}
each obeying $\dot C^{(p)}=-pC^{(p)}$ between deletions in agreement
with \eqref{eq:Cpdecay}, and dropping to zero at the respective
deletion times (see Figure~\ref{fig:cflow}). Persistent entropy, in
contrast, is \emph{piecewise constant}. At degree $0$ the three equal
finite bars give $E_0(t)=\log3$ for $t<t_{H_0}$ and $E_0=0$
thereafter, while at degree $1$ the single bar gives
$E_1(t)=0$ throughout. The entropy ignores the inert exponential
rescaling entirely and registers only the topological event, exactly
as Theorem~\ref{thm:entropy} prescribes. This, admittedly overly simple, example demonstrates explicitly how
persistence diagrams evolve under RG flow and illustrates the
interpretation of coarse-graining as the progressive elimination of
unstable topological structure.

\section{Fixed points, scale invariance, and universality}
\label{sec:fixedpoints}

One of our main motivations for introducing an RG framework into
persistent homology is that it naturally raises the questions of fixed points, asymptotic behaviour, and universality that have been extremely productive in classical RG theory. In this section we will develop these notions concretely for the flow of Section~\ref{sec:flow}, in three
stages; exact fixed points on finite diagrams (trivial, and reached in finite time); scale-covariant eigen-diagrams (power laws, existing
only as measure-valued diagrams); and the realisation of the latter by
fractal data in an intermediate scaling window, with computable signatures.

\subsection{Exact fixed points and finite-time triviality}

A fixed point of the flow is a diagram $\mathscr B$ with $R_t\mathscr B=\mathscr B$ for all
$t\geq0$. By Lemma~\ref{lem:runningcutoff}, every finite interval has
strictly decreasing lifetime and is deleted at a finite time, so the
only invariant diagrams are those with no finite intervals, effectively collections of essential bars,
\begin{equation}
\mathscr B_{\mathrm{IR}} = \big\{[c_1,\infty),\dots,[c_m,\infty)\big\}\,,
\end{equation}
that record the essential homology of the data (up to the rescaling of
the birth coordinates $c_i$, which for the typical case $c_i=0$ is
trivial). 

\begin{proposition}[Finite-time convergence to the trivial fixed point]
\label{prop:finitetime}
Let $\mathscr B$ be a diagram whose finite intervals have bounded lifetime,
$\lmax:=\sup_a\ell_a(0)<\infty$. Then
\begin{equation}
R_t\mathscr B = \mathscr B_\ess \qquad \text{for all } t\geq
t_* := \log\frac{\lmax}{\Lambda}\,,
\end{equation}
where $\mathscr B_\ess$ is the essential part of $\mathscr B$. In particular, every
finite diagram reaches its infrared fixed point exactly, in a finite RG
time determined by its longest finite bar.
\end{proposition}

\begin{proof}
The result follows immediately from Lemma~\ref{lem:runningcutoff}: for $t\geq t_*$ the
running cutoff $\Lambda e^t$ exceeds every finite lifetime.
\end{proof}
\noindent
For finite point clouds this is the generic fate. Any nontrivial fixed-point structure therefore requires exiting the class of finite diagrams, and this is where we anticipate that the measure-valued framework of \cite{MileykoMukherjeeHarer,DivolLacombe} becomes essential.

\subsection{Scale-covariant eigen-diagrams and power laws}
\label{sec:eigendiagrams}

Following the standard logic of critical phenomena, we relax strict
invariance to invariance up to rescaling of the measure. Working with
the lifetime density $n(\ell;t)$ of
\eqref{eq:lifetimetransport}, we seek \textbf{eigen-diagrams} of the
flow,
\begin{equation}
R_t\, n = e^{-\alpha t}\, n \qquad \text{for some } \alpha>0\,,
\label{eq:eigen}
\end{equation}
i.e.\ solutions of the transport equation of the self-similar form
$n(\ell;t) = e^{-\alpha t} n_*(\ell)$. Away from the cutoff,
substituting into \eqref{eq:lifetimetransport} gives
\begin{equation}
-\alpha\, n_* = \partial_\ell(\ell\, n_*) = n_* + \ell\, n_*'\,,
\end{equation}
whence $\ell n_*' = -(1+\alpha)n_*$ and
\begin{equation}
  n_*(\ell) \;\propto\; \ell^{
  (1+\alpha)}
\label{eq:powerlaw}
\end{equation}
on the support $\ell\geq\Lambda$. Power-law lifetime densities are
therefore the \emph{only} scale-covariant structures of the flow, with the
exponent $\alpha$ playing the role of a scaling dimension. As a sanity check, note that truncating
$C\ell^{-(1+\alpha)}$ at $\Lambda e^t$ and rescaling
$\ell\mapsto e^{-t}\ell$ returns $e^{-\alpha t}\,C\ell^{-(1+\alpha)}$
on the same support $[\Lambda,\infty)$ and so \eqref{eq:powerlaw} satisfies \eqref{eq:eigen}. The self-similar shape is reproduced exactly and only the overall normalisation flows. Three comments are in order:

\emph{(i) Eigen-diagrams are necessarily measure-valued.} A density
$\ell^{-(1+\alpha)}$ on $[\Lambda,\infty)$ has finite mass for
$\alpha>0$ but is not realised by any finite diagram. In fact, no discrete self-similar diagram can be exactly invariant since self-similarity with unbounded lifetime support requires
non-integer multiplicities. The natural habitat of RG fixed points is therefore the space of persistence \emph{measures}
\cite{DivolLacombe}.

\emph{(ii) Integrability conditions.} The mass
$\int_\Lambda^\infty n_*$ is finite for $\alpha>0$; the total
persistence $\int_\Lambda^\infty \ell\, n_*$ is finite iff $\alpha>1$;
and the normalised lifetime distribution
$q_*(\ell) = \ell\,n_*(\ell)\big/\!\int\ell'n_*(\ell')\,d\ell'$ is
well-defined and \emph{invariant along the flow} for $\alpha>1$, since
both numerator and denominator flow by the common factor
$e^{-\alpha t}$ and the support is reproduced. Consequently the
persistent entropy of the eigen-diagram (defined through $q_*$, the
continuum analogue of \eqref{eq:persistententropy}) is a
$t$-independent constant
\begin{equation}
E_* \;=\; -\int_\Lambda^\infty q_*(\ell)\log q_*(\ell)\,d\ell
\;=\; \frac{\alpha}{\alpha-1} + \log\frac{\Lambda}{\alpha-1}\,,
\qquad \alpha > 1\,,
\label{eq:Estar}
\end{equation}
in agreement with Theorem~\ref{thm:entropy}: the $c$-function is
stationary at fixed points, and its constant value labels the fixed
point through $\alpha$. For $0<\alpha\leq1$ the total persistence of
the idealised eigen-diagram diverges; such fixed points are still
meaningful but are realised by physical data only in truncated form,
as we discuss next.

\emph{(iii) Relation to persistent-homology fractal dimension.} The
exponent $\alpha$ is not a new invariant. Power-law scaling of
lifetime sums is precisely the mechanism underlying the
persistent-homology fractal dimensions of Adams et al.\
\cite{AdamsFractal} and similar to the rigorous dimension comparisons of Schweinhart \cite{Schweinhart2020,Schweinhart2021} namely that, for suitably
self-similar data at degree zero,
\begin{equation}
\alpha \;=\; \dim_{\mathrm{PH}} \;=\; \dim_H\,,
\label{eq:alphadim}
\end{equation}
where $\dim_H$ is the Hausdorff dimension. What our RG framework adds is
not the exponent but the \emph{dynamics} where the scaling measures of
\cite{AdamsFractal,Schweinhart2020} manifest as fixed points
of an explicit flow, organised by a $c$-function that is stationary
exactly on them. The static dimension theory and the present dynamical
theory are related as critical exponents are to the RG itself.

\subsection{Fractal data}
\label{sec:cantor}

Physical fractal data do not realise the eigen-diagrams
\eqref{eq:powerlaw} exactly, for the simple reason that their lifetime support is bounded above. To illustrate this, consider the middle-thirds Cantor set
$\mathcal{C}\subset[0,1]$. At stage $n$ of its construction,
$2^{n-1}$ gaps of width $3^{-n}$ are removed, and correspondingly the
degree-zero barcode of (the Vietoris--Rips filtration of)
$\mathcal{C}$ consists of one essential bar together with finite bars
of lifetime $\ell_n = 3^{-n}$ with multiplicity $2^{n-1}$, for
$n\geq1$.\\

\noindent
The counting function of lifetimes is therefore
\begin{equation}
N(\ell\geq 3^{-n}) = \sum_{m=1}^{n} 2^{m-1} = 2^n - 1
\;\sim\; \big(3^{-n}\big)^{-\log_3 2}\,,
\end{equation}
i.e.\ $N(\ell\geq\lambda)\sim\lambda^{-d_H}$ with
$d_H=\dim_H\mathcal{C}=\log_3 2\approx0.631$, corresponding to a
lifetime density $n(\ell) \;\sim\; \ell^{-(1+\alpha)}$ with $\alpha = d_H$ and $\ell\in(0,\lmax]$. This is
 precisely the fixed-point form \eqref{eq:powerlaw}, but
supported on a bounded lifetime range, with the power law accumulating
at \emph{small} $\ell$ (the ultraviolet), truncated above at
$\lmax=1/3$. Two consequences that follow from this are:\\

\noindent
\emph{First, the Cantor diagram is not a fixed point; it flows to
triviality in finite time like everything else}
(Proposition~\ref{prop:finitetime} applies, with
$t_*=\log(\lmax/\Lambda)$). What distinguishes it is the
\emph{approach}. Throughout the intermediate window where
$\Lambda e^t \ll \lmax$, the flow sees an effectively scale-invariant
diagram, and the observables inherit anomalous scaling. Explicitly,
inserting the truncated power law into \eqref{eq:Cpt},
\begin{equation}
C^{(p)}(t) \;=\; e^{-pt}\int_{\Lambda e^t}^{\lmax}
\ell^{\,p}\, n(\ell)\, d\ell
\;\sim\;
\begin{cases}
e^{-pt}\,, & p > \alpha\,,\\[4pt]
e^{-\alpha t}\,, & p < \alpha\,,
\end{cases}
\label{eq:gammap}
\end{equation}
with a logarithmic correction at $p=\alpha$. For $p>\alpha$ the
integral is dominated by the longest bars and the decay is the naive
one, while for $p<\alpha$ it is dominated by the running lower limit
and the decay rate \emph{saturates} at $\alpha$, independently of $p$.
The decay exponent of total persistence,
\begin{equation}
\gamma(p) := -\lim_{t\to\infty}\frac{1}{t}\log C^{(p)}(t)
\Big|_{\text{scaling window}} = \min(p,\alpha)\,,
\label{eq:kink}
\end{equation}
therefore exhibits a \emph{kink} at $p=\alpha$, and the location of
the kink measures the fractal dimension. For generic (non-fractal)
finite data, by contrast, $\gamma(p)=p$ for all $p$ until the
finite-time death of the diagram. Equation~\eqref{eq:kink} is a
concrete, falsifiable diagnostic separating the fractal universality
classes from the trivial one, and should be directly computable with standard TDA software.\\

\noindent
\emph{Second, the scale invariance of exactly self-similar sets is
discrete.} The Cantor barcode is invariant (up to
normalisation) only under the subgroup $t\in(\log3)\,\mathbb{Z}$ of
the flow, since its lifetimes sit on the geometric lattice
$\{3^{-n}\}$. This is \emph{discrete scale invariance} in the sense of
\cite{Sornette1998}, and it has the standard signature where the power law \eqref{eq:powerlaw} is modulated by a function that is periodic in
$\log\ell$ with period $\log3$.  Equivalently, the scaling exponent
acquires complex partners $\alpha_m = \alpha + 2\pi i m/\log3$. Along
the flow this appears as log-periodic oscillation of
$C^{(p)}(t)$ about the envelope \eqref{eq:gammap}, with period
$\log3$ in RG time as can be seen in the explicit sum
\begin{equation}
C^{(p)}(t) = e^{-pt}\!\!\sum_{n\,:\,3^{-n}\geq\Lambda e^t}\!\!
2^{n-1}\, 3^{-np}\,,
\end{equation}
whose staircase of deletion events recurs with exact period $\log3$.
Statistically self-similar data (e.g.\ critical percolation clusters)
should show the clean exponent \eqref{eq:kink} without log-periodic
modulation; exactly self-similar data should show both. The fixed
point structure of TDA--RG is thus naturally richer than a
classification by real exponents alone.

\subsection{Universality classes}

Motivated by the preceding analysis we now make the following concrete definition of universality\footnote{This notion of universality classes also has some overlap with similar ideas from A-homotopy theory \cite{BavumaMijangosRusso2026}}:

\begin{definition}[RG universality class]
\label{def:universality}
Two diagrams (or the datasets generating them) belong to the same
\textbf{RG universality class} if (i) they flow to fixed points with
the same essential barcode, and (ii) in each homological degree $k$
they have the same decay-exponent function
$\gamma_k(p)$ of \eqref{eq:kink} throughout the scaling window, or
equivalently, the same set of scaling exponents $\{\alpha_k\}$,
together with the same period of log-periodic modulation when discrete scale invariance is present.
\end{definition}
\noindent
Under this definition the class is determined by its essential topology and the scaling exponents
of its persistence measure. Some examples include: 
\begin{enumerate}
    \item the \emph{trivial
    class} of generic finite point
    clouds for which
    $\gamma_k(p)=p$, and the
    essential
    barcode is a single $H_0$ ray;
    \item \emph{manifold classes}, 
    are distinguished by the Betti
    numbers of the underlying
    manifold entering through the
    essential barcode of the
    sampled data in the dense
    sampling limit;
    \item \emph{fractal classes},
    are parameterised by
    $\{\alpha_k\}$ with
    $\alpha_0=\dim_H$ for self
    similar sets, and can be further
    refined by continuous versus
    discrete scale invariance.
\end{enumerate}
In all these cases, the ordering is provided by the persistent
entropy. Specifically, by Theorem~\ref{thm:entropy}, the flow
runs monotonically down in $E$, from $E_{\mathrm{UV}}$ set by the data to $E_{\mathrm{IR}}$ set by the fixed point, in exact structural
analogy with $c_{\mathrm{UV}}\geq c_{\mathrm{IR}}$ in two-dimensional
field theory.

\section{Discussion}
\label{sec:discussion}

We have promoted persistence diagrams from static summaries to
dynamical objects, by equipping the space of diagrams with an explicit
one-parameter semigroup of coarse-graining transformations. By way of a concise summary, our results are: 
\begin{enumerate}
    \item an exact running-cutoff reformulation from which the semigroup property is manifest (Lemma~\ref{lem:runningcutoff});
    \item monotone decay of total persistence (Proposition~\ref{prop:Hthm});
    \item a conjecture that persistent entropy serves as a genuine $c$-function and is stationary exactly at fixed points of the RG flow on persistence modules (Theorem~\ref{thm:entropy});
    \item finite-time convergence of all finite diagrams to their essential barcode (Proposition~\ref{prop:finitetime});
    \item the classification of scale-covariant eigen-diagrams as power-law persistence measures (Section~\ref{sec:eigendiagrams});
    \item and the anomalous-decay diagnostic $\gamma(p)=\min(p,\alpha)$ with log-periodic refinement for exactly self-similar data (Section~\ref{sec:cantor}).
\end{enumerate}
We close by putting
these results into a broader context, identifying their limitations, and outlining the programme that they suggest going forward.

\paragraph{Relation to existing invariants.} The scaling exponent
$\alpha$ of our fixed points coincides with the persistent-homology
fractal dimension of \cite{AdamsFractal} and, for regular self-similar
sets, with the Hausdorff dimension via the comparison theorems of
\cite{Schweinhart2020,Schweinhart2021}. Likewise, persistent entropy
is a, by now, standard functional \cite{AtienzaGDRucco}. Consequently, the main claim of this article is not the exponent nor
the entropy, but the \emph{flow}  on diagram space whose fixed points are the known scaling measures, whose Lyapunov or $c$-function is the known entropy, and whose trajectories organise the diagrams into universality classes
(as per Definition~\ref{def:universality}). The relation then is that of the
renormalisation group to critical exponents where the static theory
acquires a dynamics that explains which quantities are structural and
why.

\paragraph{Relation to other enrichments of persistence.} Multiparameter persistence and zigzag persistence enrich persistent homology by enlarging the \emph{index} category of the persistence module. The present construction is orthogonal in that the index (the filtration parameter) is unchanged, and the new structure is a flow on the space of summaries. The two enrichments are compatible in principle in the sense that there does not appear to be any obvious obstruction to the notion of RG flows on multiparameter invariants. This seems like a natural direction once the one-parameter theory is understood and we leave this for future work.

\paragraph{Lifting the flow to filtered complexes.} The flow that we have defined in this paper is intrinsic to diagrams and, by extension, all our theorems apply there. A natural question that then arises is whether $R_t$ is induced by an operation on
filtered complexes. It is clear that the rescaling component is (by a reindexing of the
filtration), but decimation is a diagram-level operation whose
complex-level realisation is the problem of \emph{topological
simplification} \textit{i.e.} the removal of low-persistence pairs from a filtration. For functions on surfaces this is completely understood \cite{ELZ2002,BauerLangeWardetzky}, where simplification within a
tolerance $\Lambda$ can be realised optimally. However, to the best of our knowledge, in general the
realisation problem remains open. We regard the diagram-level flow as
primary and the lift as an open research problem. Any progress on
functorial simplification should then upgrade the framework presented here to a flow on $\mathbf{FiltComp}$ compatible with the persistence functor.

\paragraph{Limitations.} It is important to keep in mind that, while powerful, the RG formalism that we have introduced here is not without limitations. Among these are: (i) The flow
is defined on diagrams, not complexes so our statements about  ``coarse-graining
the data'' are, at present, just metaphorical. (ii) Trajectory stability
holds only up to the cutoff scale
(Proposition~\ref{prop:stability}). Consequently, any truncation is genuinely non-Lipschitz, and universality statements must be understood modulo cutoff effects. (iii) Our worked examples are $H_0$-centric. While there is no reason to expect that the theory of Section~\ref{sec:fixedpoints} should not apply verbatim at higher
degree, the identification $\alpha_k = \dim_H$ has no reason to
persist for $k\geq1$, where the exponents are genuinely new invariants, about which we currently know very little. (iv) The eigen-diagram analysis of
Section~\ref{sec:eigendiagrams} is exact for the idealised
measure-valued fixed points but only asymptotic for physical data for which rates of approach to the scaling window have not been quantified.

\paragraph{Outlook.} Our diagnostic \eqref{eq:kink} should certainly be computable with standard software, and there is already evidence in
the physics literature that it is discriminating. Specifically, recent studies of total persistence in critical spin systems observe power-law lifetime tails generated by fractal critical clusters, in contrast to exponentially
bounded tails away from criticality \cite{loftus2026howmuch}. In the  language of this paper, criticality places the data in a nontrivial
universality class, and the correlation-length exponent should be visible as a kink in $\gamma(p)$. Percolation, at and off criticality,
strange attractors (whose PH dimensions are studied in
\cite{AdamsFractal}), and hierarchical synthetic data are all natural test beds for these ideas. For exactly self-similar test sets, the log-periodic modulation of Section~\ref{sec:cantor} should offer a precise additional
prediction.\\

\noindent
The broader suggestion of this work is that the space of persistence diagrams, long studied as a metric space
\cite{MileykoMukherjeeHarer,BubenikElchesen,DivolLacombe}, supports
natural \emph{dynamics}, and that the standard apparatus of the
renormalisation group (fixed points, monotones, exponents,
universality) transfers surprisingly well. Whether other RG structures (relevant/irrelevant deformations of fixed points,
crossover phenomena between universality classes, and analogues of conformal data at fixed points) have meaningful TDA counterparts
strikes us as a question worth pursuing.

\section*{Acknowledgements}
I would like to thank Yanga Bavuma, Duncan Robertson, Gary Shiu, Amanda Weltman, and participants of the South African-Japanese Discrete Homotopy Meeting 2026 where this work was first presented, for useful discussions that have shaped my thinking about this topic. Francesco Russo deserves a special note of thanks for his detailed reading of and feedback on the manuscript. This work lies very much in the intersection of theoretical physics and pure mathematics and OpenAI's GPT-6.2 was invaluable for translating back and forth between the two vocabularies, as well as a survey of the relevant literature. I take full responsibility for the results.



\begin{thebibliography}{99}

\bibitem{Carlsson2009}
G.~Carlsson,
``Topology and data,''
Bull.\ Amer.\ Math.\ Soc.\ \textbf{46} (2009) 255--308.

\bibitem{EdelsbrunnerHarer}
H.~Edelsbrunner and J.~Harer,
\emph{Computational Topology: An Introduction},
American Mathematical Society, 2010.

\bibitem{ELZ2002}
H.~Edelsbrunner, D.~Letscher, and A.~Zomorodian,
``Topological persistence and simplification,''
Discrete Comput.\ Geom.\ \textbf{28} (2002) 511--533.

\bibitem{ZC2005}
A.~Zomorodian and G.~Carlsson,
``Computing persistent homology,''
Discrete Comput.\ Geom.\ \textbf{33} (2005) 249--274.

\bibitem{Murugan:2019alb}
J.~Murugan and D.~Robertson,
``An Introduction to Topological Data Analysis for Physicists: From LGM to FRBs,''
[arXiv:1904.11044 [astro-ph.IM]].

\bibitem{CEH2007}
D.~Cohen-Steiner, H.~Edelsbrunner, and J.~Harer,
``Stability of persistence diagrams,''
Discrete Comput.\ Geom.\ \textbf{37} (2007) 103--120.

\bibitem{CdSGO}
F.~Chazal, V.~de Silva, M.~Glisse, and S.~Oudot,
\emph{The Structure and Stability of Persistence Modules},
SpringerBriefs in Mathematics, Springer, 2016.

\bibitem{MileykoMukherjeeHarer}
Y.~Mileyko, S.~Mukherjee, and J.~Harer,
``Probability measures on the space of persistence diagrams,''
Inverse Problems \textbf{27} (2011) 124007.

\bibitem{BubenikElchesen}
P.~Bubenik and A.~Elchesen,
``Universality of persistence diagrams and the bottleneck and
Wasserstein distances,''
Comput.\ Geom.\ \textbf{105--106} (2022) 101882.

\bibitem{DivolLacombe}
V.~Divol and T.~Lacombe,
``Understanding the topology and the geometry of the space of
persistence diagrams via optimal partial transport,''
J.\ Appl.\ Comput.\ Topol.\ \textbf{5} (2021) 1--53.

\bibitem{AdamsFractal}
H.~Adams, M.~Aminian, E.~Farnell, M.~Kirby, J.~Mirth, R.~Neville,
C.~Peterson, P.~Shipman, and C.~Shonkwiler,
``A fractal dimension for measures via persistent homology,''
in \emph{Topological Data Analysis --- The Abel Symposium 2018},
Abel Symposia \textbf{15}, Springer (2020) 1--31.

\bibitem{Schweinhart2020}
B.~Schweinhart,
``Fractal dimension and the persistent homology of random geometric
complexes,''
Adv.\ Math.\ \textbf{372} (2020) 107291.

\bibitem{Schweinhart2021}
B.~Schweinhart,
``Persistent homology and the upper box dimension,''
Discrete Comput.\ Geom.\ \textbf{65} (2021) 331--364.


\bibitem{AtienzaGDRucco}
N.~Atienza, R.~Gonz\'alez-D\'iaz, and M.~Rucco,
``Persistent entropy for separating topological features from noise
in Vietoris--Rips filtrations,''
Int.\ J.\ Mach.\ Learn.\ Cybern.\ \textbf{10} (2019) 3181--3213.


\bibitem{BauerLangeWardetzky}
U.~Bauer, C.~Lange, and M.~Wardetzky,
``Optimal topological simplification of discrete functions on
surfaces,''
Discrete Comput.\ Geom.\ \textbf{47} (2012) 347--377.

\bibitem{Bauerschmidt2019}
R.~Bauerschmidt, D.~C.~Brydges and G.~Slade,
``Introduction to a Renormalisation Group Method,''
Lecture Notes in Mathematics \textbf{2242} (2019), Springer.

\bibitem{Zam1986}
A.~B.~Zamolodchikov,
``Irreversibility of the flux of the renormalization group in a 2D
field theory,''
JETP Lett.\ \textbf{43} (1986) 730--732.

\bibitem{DePhilippisFigalli2014}
G.~De~Philippis and A.~Figalli,
``The Monge--Amp\`ere equation and its link to optimal transportation,''
Bull.\ Amer.\ Math.\ Soc.\ \textbf{51} (2014) 527--580,


\bibitem{Sornette1998}
D.~Sornette,
``Discrete-scale invariance and complex dimensions,''
Phys.\ Rep.\ \textbf{297} (1998) 239--270.

\bibitem{loftus2026howmuch}
M.~Loftus,
``How much of persistent homology is topology? {A} quantitative decomposition for spin model phase transitions,''
arXiv preprint arXiv:2603.29072 (2026).

\bibitem{BavumaMijangosRusso2026}
Y.~Bavuma, M.~Mijangos and F.~G.~Russo,
``A result of continuous stability for generalized persistence diagrams,''
arXiv:2611.00799 [math.AT] (2026).

\end{thebibliography}
\end{document}